\documentclass[11pt,a4paper]{article}

\usepackage[utf8]{inputenc}
\usepackage[T1]{fontenc}
\usepackage{lmodern}
\usepackage{amsmath,amssymb}
\usepackage[margin=2.6cm]{geometry}
\usepackage[colorlinks=true,linkcolor=blue,citecolor=blue,urlcolor=blue]{hyperref}
\usepackage{xcolor}
\usepackage{authblk}    
\usepackage{orcidlink}  

\newcommand{\eps}{\varepsilon}
\newcommand{\dd}{\mathrm{d}}
\newcommand{\F}{\mathcal{F}}
\newcommand{\fe}{\mathsf{f}}                 
\newcommand{\K}{\mathcal{K}}                 
\newcommand{\cl}{\mathrm{cl}}
\newcommand{\q}{\mathrm{q}}
\newcommand{\avg}[1]{\left\langle #1 \right\rangle}
\newcommand{\cum}[1]{\left\langle #1 \right\rangle_{c}}
\newcommand{\PV}{\mathrm{P}\!\!\int}

\title{Multi-time quantum correlations of a conserved density\\
from macroscopic fluctuation theory}

\author[1]{Denis Bernard~\orcidlink{0000-0002-5492-8360}}
\author[2]{Laura Foini~\orcidlink{0009-0007-4906-5533}}
\affil[1]{Laboratoire de Physique de l'\'Ecole Normale Sup\'erieure, CNRS, ENS \& PSL University, Sorbonne Universit\'e, Universit\'e Paris Cit\'e, 75005 Paris, France}
\affil[2]{IPhT, CNRS, CEA, Universit\'e Paris-Saclay, 91191 Gif-sur-Yvette, France}
\date{\today}

\begin{document}
\maketitle

\begin{abstract}
We formulate, in the language of macroscopic fluctuation theory (MFT), the correspondence between the multi-time correlations of a conserved density in a diffusive quantum system and the correlation functions of fluctuating hydrodynamics. At hydrodynamic scales, each anti-commutator in a nested quantum correlator is replaced by the fluctuating density $n$, and each commutator by
the response operator $\pi=-\partial_z(\sigma(n)\partial_zp)$, where $p$ is the
response field and $\sigma$ the mobility. The correspondence maps the quantum fluctuation--dissipation relations, which become classical for
$\hbar\omega\ll k_BT$, onto their MFT counterparts. We give the two- and three-point functions at leading order for arbitrary transport coefficients;
from three points on, the density dependence of the mobility in $\pi$ contributes at leading order. We also include a brief review of the computation of correlation functions in weak-noise stochastic differential equations (SDEs), and apply it to MFT.
\end{abstract}

\section{Introduction}

Macroscopic fluctuation theory describes the large-scale fluctuations of
diffusive systems in terms of two transport coefficients, the diffusivity
$D(n)$ and the mobility $\sigma(n)$~\cite{Bertini2015,Derrida2007}. When the
underlying microscopic model is quantum, the density $\rho(x)$ is an operator
and a multi-time correlation function is not a single object: at $\ell$ points
and fixed time ordering there are $2^{\ell-1}$ inequivalent combinations of
commutators and anti-commutators. The question addressed here is which of them
MFT describes, and how.

For two points the answer is standard. The anti-commutator is the correlation
of the hydrodynamic density, and the commutator is the linear response to a
potential coupled to the density, obtained from the linearized hydrodynamic
equations with a source~\cite{KadanoffMartin1963,Kovtun2012,HartnollLucasSachdev2018}.
The purpose of this note is to write the corresponding statement for the
nonlinear, stochastic dynamics of fluctuating hydrodynamics and for
correlations of any order, as a leg-by-leg dictionary,
Eq.~\eqref{eq:dictionary}, that can be used directly within MFT.

The ingredients of this dictionary are not new. The effective field theory of
hydrodynamics on the Schwinger--Keldysh
contour~\cite{GloriosoLiu2018,Delacretaz2026Boulder}
constructs the action of the slow modes from symmetries and from a dynamical
KMS condition, and its classical limit is an MSR action for fluctuating
hydrodynamics. For a single diffusive density it has been used to compute
fluctuation corrections to the two-point function~\cite{ChenLin2019} and the
three- and four-point functions of the density, which were tested in a
classical lattice gas~\cite{DelacretazMishra2024}. 

Three-point functions with one and two response legs were obtained from it at
tree level, in Fourier space~\cite{DelacretazMishra2024}; there the external potential
couples to the noise field through the mobility, and one can recognize the operator $\pi$ of
Eq.~\eqref{eq:pi} below. The same operator couples to an external potential in MFT~\cite{Bertini2015}. The correspondence is thus contained in those frameworks.
%
What we have not found written explicitly is the resulting
rule in real time and at any order: each commutator of a nested correlator is
replaced by the composite operator $\pi$, with the mobility evaluated on the
fluctuating density. 
This dependence matters: from three points on, the fluctuations of $\sigma(n)$
at the response point contribute to the cumulants at leading order in the noise,
so that the mobility in the definition of $\pi$ cannot be replaced by its value
$\sigma(n_0)$ at the equilibrium mean density.
Our aim is to make this rule available in the
language of MFT, together with the checks that go with it:
a proof, within MFT, of the multi-time FDT that the rule must respect, the
limit in which the quantum FDT becomes classical, and the explicit two- and
three-point functions, including the structure that the FDT leaves free.

Section~\ref{sec:mft} recalls the elements of MFT that are needed.
Section~\ref{sec:map} states the correspondence. Section~\ref{sec:fdt} checks
it against the fluctuation--dissipation theorem (FDT) on both sides, and
specifies in which limit the quantum FDT becomes the classical one.
Section~\ref{sec:explicit} gives the two- and three-point functions at leading
order in the noise. Appendix~\ref{app:weaknoise} summarizes the weak-noise
expansion for a finite number of variables, on which Section~\ref{sec:explicit}
relies, and Appendix~\ref{app:fdtproof} contains the proof of the
multi-time FDT in MFT.

\section{Macroscopic fluctuation theory}
\label{sec:mft}

\subsection{MFT basics}

The macroscopic fluctuation theory is a particular form of fluctuating hydrodynamics.
We consider a locally conserved density $n(z,\tau)$ in macroscopic units, with diffusive rescaling, $z=x/L$ and $\tau=t/L^2$, where $L$ is the coarse-graining length in microscopic units. We write formulas in one dimension; in $d$ dimensions $\partial_z\to\nabla$. At temperature $T$, with $k_B$ the Boltzmann constant, the density obeys~\cite{Bertini2015}
\begin{equation}
\partial_\tau n=\partial_z\big(D(n)\,\partial_z n\big)
-\partial_z\big(\sqrt{\eps\,k_BT\,\sigma(n)}\;\xi\big),
\label{eq:fh}
\end{equation}
with noise strength $\eps\sim L^{-d}$ and white noise $\xi$,
\begin{equation*}
\avg{\xi(z,\tau)\xi(z',\tau')}=\delta(z-z')\,\delta(\tau-\tau').
\end{equation*}
Eq.~\eqref{eq:fh} is a weak-noise SDE in the thermodynamic limit, $\eps\ll1$.

Assuming equilibrium at initial time $\tau_i$, in the Martin--Siggia--Rose--Janssen--De~Dominicis
representation~\cite{MSR1973,Janssen1976,DeDominicis1976}, with response field
$p(z,\tau)$, the weight of a history on the time interval $[\tau_i,\tau_f]$ is $e^{-S[n,p]}$, with
\begin{equation}
S[n,p]=\frac1\eps\int_{\tau_i}^{\tau_f}\!\dd\tau\!\int\!\dd z
\Big[p\,\partial_\tau n-p\,\partial_z\big(D(n)\partial_z n\big)
-\frac{k_BT\,\sigma(n)}{2}\,(\partial_z p)^2\Big]
+\frac\beta\eps\,\F[n(\cdot,\tau_i)] ,
\label{eq:action}
\end{equation}
where $\beta:=1/k_BT$. The temperature enters explicitly only through the noise term and the initial measure. The last term draws the initial condition from the equilibrium measure at density $n_0$, (recall that $z=x/L$ is a rescaled variable)
\begin{equation}
P_{\rm eq}[n]\propto e^{-\beta\F[n]/\eps},\qquad
\F[n]=\int\!\dd z\,\big[\fe(n)-\fe(n_0)-\fe'(n_0)(n-n_0)\big],
\label{eq:eq}
\end{equation}
with $\fe(n)$ the free-energy density (per unit volume) of the system at temperature $T$.
Throughout this note, we assume the system to be at equilibrium at temperature $T$ and mean density $n_0$. Extending the quantum-to-MFT correspondence we are going to discuss to non-equilibrium settings would be worth considering.

Let $\kappa:= 1/\fe''(n)=\partial n/\partial\mu$ be the static susceptibility or compressibility, so that the
equal-time variance of the density is $\eps k_BT\kappa$. The Einstein relation reads
\begin{equation}
\sigma=2D\kappa,\quad \mathrm{or}\quad 2D(n)=\sigma(n) \fe''(n).
\label{eq:Einstein-D}
\end{equation}
This relation is a local detailed balance condition\footnote{In non-equilibrium MFT, while preserving this local detailed balance, global detailed balance is broken by the boundary conditions driving the system away from equilibrium.}.
Let $\mu(z):=\delta\F/\delta n(z)=\fe'(n)-\fe'(n_0)$ be the local chemical potential, measured from
that of the reservoir, and define the (negative) self-adjoint operator $\Delta_\sigma$,
\begin{equation}
\Delta_\sigma\,g:=\partial_z\big(\sigma(n)\,\partial_z g\big).
\label{eq:G}
\end{equation}
Since $\partial_z\mu=\fe''(n)\partial_z n$, the Einstein relation \eqref{eq:Einstein-D} is equivalent to
\begin{equation}
u(n):=\partial_z\big(D(n)\partial_z n\big)=\tfrac12\,\Delta_\sigma\,\mu ,
\label{eq:db}
\end{equation}
which is the detailed-balance condition: the drift $u$ in \eqref{eq:fh} is the gradient of the free energy in the metric set by the noise. Compare with \eqref{eq:dbsde} in Appendix \ref{app:weaknoise}. By integration by parts, the noise term of the action is
$\frac{k_BT}{2}\int p\,\Delta_\sigma\,p$.

Eliminating $p$, the weight of a history with current $j$, $\partial_\tau n+\partial_zj=0$, is
$\exp\{-\frac{1}{2\eps k_BT}\int(j-J(n))\,\sigma(n)^{-1}(j-J(n))\}$, with
$J(n)=-D(n)\partial_zn$. With $\sigma=2\chi_{\rm B}$, where $\chi_{\rm B}$ is the mobility of
Ref.~\cite{Bertini2015} (denoted $\chi$ there), this is the fundamental MFT formula, Eq.~(1.3), of
Ref.~\cite{Bertini2015}, with the Einstein relation $D=\chi_{\rm B}\fe''$ and $\eps$ scaling as the inverse volume.

\subsection{Response to a potential}
We now discuss how the MFT fluctuating hydrodynamics \eqref{eq:fh} is modified by adding an external potential (not a force). This will be used to write the quantum-to-MFT correspondence in the following Section.

An external potential couples to the density so that the free energy gets perturbed as,
$\F\to\F-\int\dd z\,f(z,\tau)\,n(z)$. Then, the chemical potential gets shifted as $\mu\to\mu-f$, and by the detailed balance equation~\eqref{eq:db}, the drift becomes $u+h_f$ with
\begin{equation}
h_f=-\tfrac12\,\partial_z\big(\sigma(n)\,\partial_z f\big)=-\tfrac12\,\Delta_\sigma f .
\label{eq:hf}
\end{equation}
The potential drives the current $\frac12\sigma(n)\partial_zf$, proportional
to the local mobility, and modifies Eq.~\eqref{eq:fh} into~\cite{Bertini2015}
\begin{equation}
\partial_\tau n=\partial_z\Big(D(n)\,\partial_z n - \frac12 \sigma(n)\partial_zf-\sqrt{\eps\,k_BT\,\sigma(n)}\;\xi\Big).
\label{eq:with-f-external}
\end{equation}
The action \eqref{eq:action} changes by $-\tfrac1\eps\int p\,h_f$, and two integrations by parts give
\begin{equation}
S_f[n,p]=S[n,p]-\frac1{2\eps}\int\!\dd\tau\,\dd z\; f\,\pi,
\label{eq:Sf}
\end{equation}
with
\begin{equation}
\pi(z,\tau):=-\partial_z\big(\sigma(n)\,\partial_z p\big)(z,\tau)=-\Delta_\sigma\,p(z,\tau) .
\label{eq:pi}
\end{equation}
The mobility in $\pi$ is evaluated on the fluctuating density. Since $S_f$ is
quadratic in $p$, the equation obtained by varying $p$ holds inside
correlation functions at non-coincident points: $\partial_\tau n=u(n)+h_f+k_BT\,\pi$. Comparing
with Eq.~\eqref{eq:fh}, $k_BT\,\pi$ is the noise term
$-\partial_z (\sqrt{\eps\,k_BT\,\sigma(n)}\,\xi)$ expressed through the response field.

Adding a source to the density, we define the generating functional
\begin{equation}
Z[\lambda,f]:=\int\!\mathcal Dn\,\mathcal Dp\;
\exp\Big(-S_f[n,p]+\frac1\eps\int\!\dd\tau\,\dd z\;\lambda\,n\Big),
\label{eq:Z}
\end{equation}
and write $\avg{\cdots}_f$ for averages with weight $e^{-S_f}$,
$\avg{\cdots}\equiv\avg{\cdots}_{f=0}$, and $\cum{\cdots}$ for cumulants.
Since $S_f$ is linear in $f$,
\begin{equation}
\frac{\delta\avg{Y}_f}{\delta f(z,\tau)}=\frac1{2\eps}\,\avg{Y\,\pi(z,\tau)}_f
\label{eq:insertion}
\end{equation}
for any $Y$ independent of $f$, and repeated derivatives insert several $\pi$
with no contact terms. Correlations containing $\pi$ are therefore nonlinear
responses of density correlations to the potential $f$. They obey a general causality property: a correlation vanishes when its latest
time carries a $\pi$, since the potential cannot affect the past. As a consequence, correlation of $\pi$'s alone always has a $\pi$ at
its latest time, so it vanishes, and since this holds at any $f$, all functional
derivatives of $Z[0,f]$ vanish, in particular  $Z[0,f]=1$ for any $f$.

\section{Quantum-to-MFT correspondence}
\label{sec:map}

\subsection{Quantum correlators as nonlinear responses}

Consider a quantum system with Hamiltonian $H$ and conserved density
$\rho(x)$, in equilibrium at inverse temperature $\beta$ and mean density
$n_0$, perturbed by a potential,
\begin{equation}
H\to H-\int\!\dd x\; f_Q(x,t)\,\rho(x).
\label{eq:Hpert}
\end{equation}
On the Keldysh contour~\cite{Kamenev2011,Chou1985}, with $\rho_\pm$ the density on the forward and backward branches, let
$\rho_\cl=\frac12(\rho_++\rho_-)$ and $\rho_\q=\rho_+-\rho_-$. The
perturbation~\eqref{eq:Hpert} couples to $\rho_\q$. With a source $\lambda$ for $\rho_\cl$, we define the quantum generating function
\begin{equation}
Z_Q[\lambda,f_Q]:=\avg{\hat T_C\exp\int\!\dd t\,\dd x\,
\Big[\lambda\,\rho_\cl+\frac{i}{\hbar}\,f_Q\,\rho_\q\Big]},
\label{eq:ZQ}
\end{equation}
where $\hat T_C$ orders along the contour. A derivative with respect to $f_Q$ inserts $\frac i\hbar\rho_\q$, so
\begin{equation}
\Big(\frac i\hbar\Big)^{m}
\avg{\rho_\cl(1)\cdots\rho_\cl(k)\,\rho_\q(k+1)\cdots\rho_\q(k+m)}
=\frac{\delta^m\avg{\rho_\cl(1)\cdots\rho_\cl(k)}}
{\delta f_Q(k+1)\cdots\delta f_Q(k+m)}\bigg|_{f_Q=0},
\label{eq:Qresp}
\end{equation}
which for $k=m=1$ is the Kubo formula~\cite{Kubo1957,Kubo1966}. As in MFT,
$Z_Q[0,f_Q]=1$, and a correlation vanishes when its latest time carries a
quantum component.

By construction of the Keldysh contour, for a given ordering $t_1>t_2>\dots>t_\ell$ and labels $a_j\in\{\cl,\q\}$ with $a_1=\cl$, the contour-ordered correlation is a nested
(anti)-commutator of Heisenberg operators
$\rho_j\equiv\rho(x_j,t_j)$~\cite{Chou1985,WangHeinz2002}:
\begin{equation}
\avg{\rho_{a_1}(1)\cdots\rho_{a_\ell}(\ell)}=\avg{O_\ell},\qquad
O_1=\rho_1,\qquad
O_j=\begin{cases}
\tfrac12\{O_{j-1},\rho_j\}, & a_j=\cl,\\[2pt]
[O_{j-1},\rho_j], & a_j=\q .
\end{cases}
\label{eq:nested}
\end{equation}
There are $2^{\ell-1}$ such structures at $\ell$ points. For example, for $t_1>t_2>t_3$,
\begin{gather*}
\avg{\rho_\cl(1)\rho_\cl(2)}=\tfrac12 \avg{\{\rho(1),\rho(2)\}},\qquad
\avg{\rho_\cl(1)\rho_\q(2)}=\avg{[\rho(1),\rho(2)]},\\
\avg{\rho_\cl(1)\rho_\q(2)\rho_\cl(3)}=\tfrac12\avg{\{[\rho(1),\rho(2)],\rho(3)\}},
\end{gather*}
and so on.

\subsection{The dictionary}

We consider the diffusive hydrodynamic regime, $x=Lz$, $t=L^2\tau$, with $L$ much larger
than all microscopic lengths and $f_Q$ varying on these scales. Two
identifications are made.

\smallskip\noindent
\emph{(a) Density.} The classical component is the hydrodynamic density,
$\rho_\cl(x,t)\to n(z,\tau)$. We normalize the noise as $\eps\sim L^{-d}$ (i.e. $\eps\sim 1/L$ in one dimension), so that correlation functions of $\rho_\cl$ and of $n$ coincide without further factors: for
instance the equal-time variance $\eps k_BT\kappa\,\delta(z-z')$ is the microscopic
$k_BT\kappa\,\delta(x-x')$.

\smallskip\noindent
\emph{(b) Source.} A potential varying on hydrodynamic scales enters the
coarse-grained description only through the local free energy: the term
$-\beta\int f_Q\,\rho$ in $\beta H$ becomes the term $-\frac\beta\eps\int f\, n$ in
$\beta\F/\eps$, i.e.\ the perturbation $\F\to\F-\int f n$ of
Section~\ref{sec:mft}, 
with
\begin{equation}
f(z,\tau)=f_Q(x,t) .
\label{eq:source}
\end{equation}
Since space and time are rescaled as $x=Lz$, $t=L^2\tau$, space--time
integrals carry the Jacobian $L^{d+2}$,
for instance $\int\dd x\,\dd t\,f_Q(x,t)(\cdots)=L^{d+2}\int\dd z\,\dd\tau\,f(z,\tau)(\cdots)$,
so that a functional derivative with respect to $f_Q(x,t)$ is $L^{-(d+2)}$ times
the functional derivative with respect to $f(z,\tau)$. No factor of temperature
appears, since $\beta$ multiplies both $H$ and $\F/\eps$.
The quantum potential is thus the field $f$ of Section~\ref{sec:mft}. It
shifts the chemical potential and is not a force added to the current.
At the level of the free energy $f$ couples to $n$, as $f_Q$ couples to
$\rho$ in the Hamiltonian; at the level of the dynamical action this
coupling produces, through detailed balance, the term
$-\frac1{2\eps}\int f\,\pi$ of Eq.~\eqref{eq:Sf}, just as $f_Q$ couples to
$\rho_\q$ in the Keldysh action~\eqref{eq:ZQ}.

\smallskip
Together, (a) and (b) identify the two generating functionals,
\begin{equation}
\boxed{\;
Z_Q[\lambda,f_Q]\;\longleftrightarrow\;Z[\lambda,f]\Big|_{f=f_Q}.
\;}
\label{eq:ZZ}
\end{equation}
Combining Eqs.~\eqref{eq:Qresp} and~\eqref{eq:source} with the insertion
rule~\eqref{eq:insertion} and $\eps=L^{-d}$, the dependence on $d$ drops out, and we obtain the dictionary (recall that $z,\tau$ are the reduced variables $z=x/L,\tau=t/L^2$)
\begin{equation}
\boxed{\;
\rho_\cl(x,t)\;\longrightarrow\;n(z,\tau),
\qquad
\frac i\hbar\,\rho_\q(x,t)\;\longrightarrow\;
\frac{1}{2L^2}\,\pi(z,\tau),
\qquad
\pi=-\partial_z\big(\sigma(n)\,\partial_z p\big)
\;}
\label{eq:dictionary}
\end{equation}
to be applied leg by leg inside correlation functions,
\begin{equation}
\Big(\frac i\hbar\Big)^{m}
\avg{\rho_\cl(1)\cdots\rho_\cl(k)\,\rho_\q(k+1)\cdots\rho_\q(k+m)}
\;\longrightarrow\;
\Big(\frac{1}{2L^2}\Big)^{m}
\avg{n_1\cdots n_k\,\pi_{k+1}\cdots \pi_{k+m}} ,
\label{eq:dictcorr}
\end{equation}
for any time ordering of the $k+m$ points. The factor $L^{-2}$ converts a
time derivative, $\partial_t=L^{-2}\partial_\tau$, and the factor $\frac12$
comes from the Einstein relation through Eq.~\eqref{eq:hf}. Since the map is
multiplicative and one-point functions agree ($\avg{\rho_\cl}=\avg{n}=n_0$,
$\avg{\rho_\q}=\avg{\pi}=0$), it holds equally for cumulants, with each $\pi_j$
treated as a single operator.

The coarse-graining length can be removed altogether. With $\eps=L^{-d}$, the
change of variables $z=x/L$, $\tau=t/L^2$ maps the action~\eqref{eq:action}
onto the same action in the variables $(x,t)$ with $\eps=1$, and the
dictionary becomes
$\frac i\hbar\rho_\q(x,t)\to \frac12\,\pi(x,t)$, with $\pi=-\partial_x(\sigma(n)\partial_xp)$.
In these variables there is no explicit small parameter: the weak-noise
expansion used below becomes an expansion in inverse powers of the separations
between the points, in microscopic units.

With Eq.~\eqref{eq:nested}, for two points, $t_1>t_2$,
\begin{equation}
\frac12\avg{\{\rho_1,\rho_2\}}\to\avg{n_1n_2},
\qquad
\frac i\hbar\avg{[\rho_1,\rho_2]}\to \frac{1}{2L^2}\avg{n_1\pi_2},
\label{eq:two}
\end{equation}
and for three points, $t_1>t_2>t_3$,
\begin{equation}
\begin{aligned}
\frac14\avg{\{\{\rho_1,\rho_2\},\rho_3\}}&\to\avg{n_1n_2n_3},
&\qquad
\frac{i}{ 2\hbar}\avg{[\{\rho_1,\rho_2\},\rho_3]}
&\to \frac{1}{2L^2} \avg{n_1n_2\pi_3},\\[4pt]
\frac{i}{ 2\hbar}\avg{\{[\rho_1,\rho_2],\rho_3\}}
&\to \frac{1}{2L^2} \avg{n_1\pi_2n_3},
&\qquad
\Big(\frac i\hbar\Big)^{2}\avg{[[\rho_1,\rho_2],\rho_3]}
&\to \Big(\frac{1}{2L^2}\Big)^{2} \avg{n_1\pi_2\pi_3}.
\end{aligned}
\label{eq:three}
\end{equation}
In general each anti-commutator carries a factor $\frac12$ on the quantum side
and each commutator a factor $1/(2L^2)$ on the hydrodynamic side.
\medskip

Let us add a few remarks:

{\it (i) Why $\pi$ rather than $p$.}
The bare response field $p$ is conjugate to a force added to the right-hand
side of Eq.~\eqref{eq:fh}, not to a potential. At two points and leading
order, Eq.~\eqref{eq:two} gives
$\frac i\hbar\avg{[\rho_1,\rho_2]}\to- \frac{\sigma_0}{2L^2}\,
\partial_{z_2}^2\avg{n_1p_2}$, with $\sigma_0=\sigma(n_0)$, which is the
Kadanoff--Martin response function~\cite{KadanoffMartin1963}, with
$\sigma_0/2=D_0\kappa_0$ and no explicit factor of $T$, since $\avg{n_1p_2}=\eps\,\theta\,\K$
(see the definition of $\K$ below). Beyond two points the operator
$-\sigma_0\,\partial_z^2p$ is no longer sufficient.

{\it (ii) Role of the density dependence of $\sigma$.}
Within the mapping the mobility in $\pi$ is evaluated on the fluctuating density
at the response point. Its effect is visible already at leading order in the
noise. Write $n=n_0+\delta n$ and
\begin{equation}
\pi_j=-\sigma_0\,\partial_{z_j}^2p_j
-\sigma_0'\,\partial_{z_j}\big(\delta n_j\,\partial_{z_j}p_j\big)
-\tfrac12\,\sigma_0''\,\partial_{z_j}\big(\delta n_j^2\,\partial_{z_j}p_j\big)
-\dots,
\label{eq:piexp}
\end{equation}
with $\sigma_0'=\sigma'(n_0)$, $\sigma_0''=\sigma''(n_0)$. A cumulant of
$\ell$ fields is $O(\eps^{\ell-1})$ (Appendix~\ref{app:weaknoise}), and inside
an $\ell$-point cumulant the first term of Eq.~\eqref{eq:piexp} is of this
order. The second contains one more field, but when $\delta n_j$ and
$\partial_{z_j}p_j$ are connected to the other legs through two different
cumulants, the product is again of order $\eps^{\ell-1}$ (for $\ell=3$,
$\eps\cdot\eps=\eps^2$). For three points, with $\tau_1,\tau_2>\tau_3$,
\begin{equation}
\cum{n_1n_2\pi_3}=-\sigma_0\,\partial_{z_3}^2\cum{n_1n_2p_3}
-\sigma_0'\,\partial_{z_3}\Big[\cum{n_2n_3}\,\partial_{z_3}\cum{n_1p_3}
+\cum{n_1n_3}\,\partial_{z_3}\cum{n_2p_3}\Big]+O(\eps^3),
\label{eq:nnpi}
\end{equation}
and, for the response at the intermediate time, $\tau_1>\tau_2>\tau_3$,
\begin{equation}
\cum{n_1\pi_2n_3}=-\sigma_0\,\partial_{z_2}^2\cum{n_1p_2n_3}
-\sigma_0'\,\partial_{z_2}\Big[\cum{n_2n_3}\,\partial_{z_2}\cum{n_1p_2}\Big]
+O(\eps^3),
\label{eq:npin}
\end{equation}
where inside the brackets the inner derivative acts on the argument of the
response field only, and we used $\avg{\delta n_j\,p_j}=0$ at coincident
points. In Eq.~\eqref{eq:npin} the pairing of $p_2$ with $n_3$ is absent by
causality. All terms displayed are of order $\eps^2$: the term in $\sigma_0'$
is not a correction, and it vanishes only if $\sigma'(n_0)=0$. For the
symmetric exclusion process, $k_BT\, \sigma(n)=2n(1-n)$ and
$k_BT\, \sigma_0'=2(1-2n_0)$, so the term is absent only at half filling; for
independent particles, $k_BT\,\sigma(n)=2n$, it is always present. (For these
lattice gases the free energy is purely entropic, $\fe\propto k_BT$, and the
usual MFT mobility is $k_BT\,\sigma$.) Both cumulants are evaluated in Section~\ref{sec:explicit}.

{\it (iii) Assumptions and validity.}
The dictionary rests on (a), which is already needed to use MFT for density
correlations, and on (b), which is how an external potential enters
hydrodynamics in local equilibrium. Two facts support the
identification~\eqref{eq:ZZ}: at times $t\gg\hbar\beta$ the Keldysh action of
slow modes reduces to an MSR action, with the quantum component playing the
role of a response
field~\cite{Kamenev2011,GloriosoLiu2018}; and the
normalization and causality properties are the same on the two sides. Within
fluctuating hydrodynamics the dictionary is exact in $\eps$. As a statement on
the microscopic model it holds up to corrections suppressed by inverse powers
of $L$ (higher gradients, non-Gaussian noise), and up to quantum corrections
controlled by $\ell_\beta/L$, where $\ell_\beta\equiv(\hbar\beta D_0)^{1/2}$ is
the distance over which the density diffuses during the thermal time
$\hbar\beta$ (Section~\ref{sec:classlimit}). The present formulation applies to diffusive systems in which the density is the only slow mode, but the extension to multiple conserved densities follows along parallel lines.

\section{Consistency with the fluctuation--dissipation theorem}
\label{sec:fdt}

Equilibrium constrains the correlators on both sides. We derive the quantum
constraints from the KMS condition, the MFT ones from time reversal, and show
that the dictionary maps the former onto the latter.

\subsection{Quantum FDT from the KMS condition}
\label{sec:kms}

Let $\avg{\cdots}=Z^{-1}\mathrm{Tr}(e^{-\beta H}\cdots)$ and
$B(t)=e^{iHt/\hbar}Be^{-iHt/\hbar}$. Since
$e^{-\beta H}B(t)\,e^{\beta H}=B(t+i\hbar\beta)$, cyclicity of the trace gives
the KMS condition~\cite{Kubo1957,MartinSchwinger1959}
\begin{equation}
\avg{B(t)\,A}=\avg{A\,B(t+i\hbar\beta)}
\label{eq:KMS}
\end{equation}
for any operator $A$, in particular for any nested combination of Heisenberg
operators at other times. Fix $A$, take $B(t)=\rho(x_\ell,t)$, and define
\begin{equation}
S(t)=\tfrac12\avg{\{A,B(t)\}},\qquad
K(t)=\frac i\hbar\avg{[A,B(t)]} .
\label{eq:SK}
\end{equation}
Let $\tilde F(\omega)$ be the Fourier transform of $F(t)=\avg{A\,B(t)}$ in
$t$ alone, $F(t)=\int\frac{\dd\omega}{2\pi}e^{-i\omega t}\tilde F(\omega)$.
By Eq.~\eqref{eq:KMS}, $\avg{B(t)A}$ has transform
$e^{\beta\hbar\omega}\tilde F$, hence
$\tilde S=\frac12(1+e^{\beta\hbar\omega})\tilde F$ and
$\tilde K=\frac i\hbar(1-e^{\beta\hbar\omega})\tilde F$. Eliminating
$\tilde F$,
\begin{equation}
\tilde K(\omega)=-\frac{2i}{\hbar}\,
\tanh\!\Big(\frac{\beta\hbar\omega}{2}\Big)\,\tilde S(\omega) .
\label{eq:qfdt}
\end{equation}
This relation is exact. Now take $t_1>\dots>t_{\ell-1}>t_\ell=t$ and
$A=O_{\ell-1}$, the nested operator of Eq.~\eqref{eq:nested} with arbitrary
labels $a_2,\dots,a_{\ell-1}$. Then $S$ and $K$ are the Keldysh structures
with a classical and a quantum leg at the earliest time, and all other legs
equal. Equation~\eqref{eq:qfdt} is thus a multi-time
FDT~\cite{Chou1985,WangHeinz2002,Haehl2017KMS}: it fixes any structure with a
quantum leg at the earliest time in terms of the one with a classical leg
there. For $\ell=2$ and $A=\rho_1$ it is the usual
$\mathrm{Im}\,R(\omega)=\frac1\hbar\tanh(\frac{\beta\hbar\omega}2)\,C(\omega)$
for $C=\frac12\avg{\{\rho_1,\rho_2\}}$ and
$R=\frac i\hbar\avg{[\rho_1,\rho_2]}\theta(t_1-t_2)$~\cite{CallenWelton1951,Kubo1966}.

The KMS condition moves an operator from one end of a product to the other.
Applied to an operator at an intermediate time, it produces orderings that
are not nested structures (for three points, $\avg{\rho_1\rho_3\rho_2}$,
which is out of time order). There is therefore no relation of this type at
intermediate times; the general structure of KMS relations among
out-of-time-order correlators is analysed in Ref.~\cite{Haehl2017KMS}.

\subsection{The classical and large-time limits}
\label{sec:classlimit}

Eq.~\eqref{eq:qfdt} simplifies for $\beta\hbar\omega\ll1$, i.e.\ at low frequency or high temperature.
In the time domain, Eq.~\eqref{eq:qfdt} reads
\begin{equation}
K(t)=\frac2\hbar\tan\!\Big(\frac{\hbar\beta}{2}\,\partial_t\Big)S(t)
=\beta\,\partial_t\Big[1+\frac{(\hbar\beta\,\partial_t)^2}{12}
+O\big((\hbar\beta\,\partial_t)^4\big)\Big]S(t) ,
\label{eq:qfdt_t}
\end{equation}
or, without expanding \cite{pottier2001quantum}:
\begin{equation}
K(t)=-\frac{2}{\hbar^2\beta}\;\PV\dd t'\;
\frac{S(t')}{\sinh\!\big[\pi(t-t')/\hbar\beta\big]} ,
\label{eq:kernel}
\end{equation}
where $\mathrm P$ denotes the principal value. The quantum FDT is nonlocal in time: it blurs the time dependence over the thermal time
$\hbar\beta$~\cite{PappalardiFoiniKurchan2022}, with a kernel that decays as
$e^{-\pi|t-t'|/\hbar\beta}$. The classical FDT, $K(t)=\beta\,\partial_t S(t)$, i.e.
\begin{equation}
\frac i\hbar\avg{O\,\rho_\q(\ell)} = \beta\,\partial_{t_\ell}\avg{O\,\rho_\cl(\ell)},
\qquad t_\ell<\text{all times in }O,
\label{eq:cfdt}
\end{equation}
with $O$ any product of classical and quantum components, is its local limit.

The precise sense of this limit is the following:

\begin{itemize}
\item \emph{It is a low-frequency limit at fixed $\hbar$ and temperature.}
The only small parameter is $\beta\hbar\omega$, where $\omega$ is the
frequency conjugate to the earliest time, with the other times fixed:
$\tanh(\beta\hbar\omega/2)\simeq\beta\hbar\omega/2$ requires
$\hbar\omega\ll k_BT$. Equivalently, $S(t)$ must vary slowly on the thermal
time $\hbar\beta$, so that the kernel in Eq.~\eqref{eq:kernel} acts as a
derivative. No limit $\hbar\to0$ is taken in the Hamiltonian: the equation of
state and the transport coefficients $\kappa$, $D$, $\sigma$ are those of the
quantum system. Only the relation between response and fluctuations of the
slow mode becomes classical.

\item \emph{It requires time separations larger than $\hbar\beta$.}
Each term of the expansion~\eqref{eq:qfdt_t} is local, but the expansion
requires $S(t')$ to be smooth within a few $\hbar\beta$ of $t'=t_\ell$. The
kernel~\eqref{eq:kernel} also probes $t'$ later than the other times, where
$B(t')$ has crossed another operator, $S$ is no longer a nested structure, and
its hydrodynamic form has kinks at $t'=t_j$. Since the kernel decays
exponentially, these regions contribute corrections of order
$e^{-\pi(t_{\ell-1}-t_\ell)/\hbar\beta}$. Equation~\eqref{eq:cfdt} thus holds
when the earliest time is separated from the others by much more than
$\hbar\beta$.

\item \emph{In the hydrodynamic regime the corrections are of order $L^{-4}$.}
Under diffusive scaling $\partial_t\sim D_0/L^2$, so that
$\hbar\beta\,\partial_t\sim(\ell_\beta/L)^2$ with
$\ell_\beta=(\hbar\beta D_0)^{1/2}$, the thermal length, and the relative correction to
Eq.~\eqref{eq:cfdt} is of order $(\ell_\beta/L)^4$. It is parametrically
smaller than the gradient corrections to fluctuating hydrodynamics itself,
which are of relative order $L^{-2}$. Within the accuracy of MFT the FDT is
therefore classical.

\item \emph{It is not uniform in temperature.} The condition is
$L\gg\ell_\beta$. Unless $D_0$ vanishes at least linearly in $T$,
$\ell_\beta$ grows as $T\to0$: the hydrodynamic window in which
Eq.~\eqref{eq:cfdt} holds shrinks, and the limits $L\to\infty$ and $T\to0$ do
not commute.
The resulting division of space-time into regions where
correlation and response obey the classical or the quantum FDT is analysed in Ref.~\cite{FoiniKurchanPappalardi2026}, for diffusion and for extended hydrodynamics such as the telegraph equation.
\end{itemize}

\noindent
Equation~\eqref{eq:cfdt} also holds for cumulants: in the expansion of both
sides into products of cumulants, only the factor containing leg $\ell$
depends on $t_\ell$, and it is a lower-order cumulant with leg $\ell$ at its
earliest time (or it vanishes on both sides if leg $\ell$ is alone).

\subsection{FDT in macroscopic fluctuation theory}
\label{sec:mftfdt}

On the MFT side the corresponding statement is exact in $\eps$. Let $O$ be
any product of densities, local functions of the density, and response
operators $\pi_j$, all at times later than $\tau_m$. Then
\begin{equation}
\avg{O\,\pi_m}=2\beta\,\partial_{\tau_m}\avg{O\,n_m},
\qquad \tau_m<\text{all times in }O ,
\label{eq:mftfdt}
\end{equation}
and the same holds for cumulants. By Eq.~\eqref{eq:insertion} this is the
classical FDT,
$\delta\avg{O}_f/\delta f(z_m,\tau_m)=\frac\beta\eps\,\partial_{\tau_m}\avg{O\,n_m}_f$: the response to a potential applied at
the earliest time is $\beta/\eps$ times the time derivative of the correlation,
also in the presence of further perturbations at later times. For Langevin
dynamics, including the case of multiplicative noise, such relations follow
from a time-reversal symmetry of the MSR
action~\cite{Aron2010}, whose quantum counterpart is a
symmetry of the Keldysh action~\cite{Sieberer2015,Aron2018}. For MFT we
establish this symmetry below and give the proof in
Appendix~\ref{app:fdtproof}. It uses only the invariance of the action and
causality, and it applies without change when $O$ contains response
operators.

To deal with time reversal, let $\mathcal{T}$ be the change of variables $(n,p)\to(n',p')$,
\begin{equation}
n'(z,\tau')=n(z,\tau),\qquad p'(z,\tau')=p(z,\tau)-2\beta\,\psi(z,\tau),\qquad
\tau'=\tau_i+\tau_f-\tau ,
\label{eq:TR}
\end{equation}
with $\psi\equiv-\Delta_\sigma^{-1}\partial_\tau n$.
Its Jacobian is unity, since it is a relabelling of time combined with a shift of $p$ by a functional of $n$. It is an involution: $\Delta_\sigma$ depends on the density at one time only, and $\partial_{\tau'}n'=-\partial_\tau n$, so
$\psi[n'](z,\tau')=-\psi[n](z,\tau)$, and applying $\mathcal{T}$ twice gives back $(n,p)$. Inserting $p=p'+2 \beta\psi$ in the integrand of the
action~\eqref{eq:action}, and using $\Delta_\sigma\psi=-\partial_\tau n$ and the
self-adjointness of $\Delta_\sigma$, one finds, under the integrals (using $\beta k_BT=1$),
\begin{equation}
p\,(\partial_\tau n-u)+\tfrac{k_BT}{2}\,p\,\Delta_\sigma\,p
=-p'\,\partial_\tau n-p'\,u+\tfrac{k_BT}{2}\,p'\,\Delta_\sigma\,p'-2\beta\,\psi\,u .
\end{equation}
Since $\partial_\tau n=-\partial_{\tau'}n'$, the first three terms are the
integrand for the reversed history. By detailed balance~\eqref{eq:db}, the
last one is a total derivative,
\begin{equation}
-2\beta\int\!\dd z\;\psi\,u=\beta\int\!\dd z\;\partial_\tau n\,\mu
=\beta\,\frac{\dd}{\dd\tau}\F[n(\cdot,\tau)] .
\end{equation}
Its integral exchanges the equilibrium weight of the initial state for that of
the final state, which is the initial state of the reversed history. Therefore
\begin{equation}
S[n,p]=S[n',p'] .
\label{eq:inv}
\end{equation}

A few remarks deserve to be spelled out:

{\it (i) From the symmetry to the FDT.}
Equation~\eqref{eq:mftfdt} follows from Eq.~\eqref{eq:inv} and causality
alone; the proof is given in Appendix~\ref{app:fdtproof}. Its mechanism is
simple. Under the change of variables~\eqref{eq:TR} each response operator
becomes $\pi=\pi'-2\beta\,\partial_{\tau'}n'$: the operator $\Delta_\sigma$ in $\pi$
cancels the nonlocal $\Delta_\sigma^{-1}$ in $\psi$, so that the shift is the
time derivative of a local density. In the reversed history the earliest point
$m$ becomes the latest one, where correlations of $\pi'_m$ vanish by
causality. Only the shift $-2\beta\,\partial_{\tau'}n'_m=2\beta\,\partial_\tau n_m$
survives, which gives Eq.~\eqref{eq:mftfdt}. The response operators at later
times are transformed and then restored, and are never expanded.

{\it (ii) Cumulants.}
Expand both sides of Eq.~\eqref{eq:mftfdt} into products of cumulants, with
the same partitions of the points and each $\pi_j$ treated as a single operator.
In each product only the factor containing the point $m$ depends on $\tau_m$.
If $m$ is alone in its factor, the two sides contain $\avg{\pi_m}=0$ and
$\partial_{\tau_m}\avg{n_m}=0$. Otherwise the factor is a lower-order cumulant
with $m$ at its earliest time. By induction on the number of points,
Eq.~\eqref{eq:mftfdt} holds for cumulants.

{\it (iii) A shortcut for density observables.}
When $O$ contains only densities, Eq.~\eqref{eq:mftfdt} has a simpler reading.
By the equation of motion $k_BT\,\pi=\partial_\tau n-u(n)$ of Section~\ref{sec:mft},
it is equivalent to $\avg{O\,u(n_m)}=-\partial_{\tau_m}\avg{O\,n_m}$ for
$\tau_m$ earliest. Since the density process is reversible, this is the time
reverse of $\partial_{\tau_m}\avg{O\,n_m}=\avg{O\,u(n_m)}$ for $\tau_m$
\emph{latest}, which holds because $\avg{O\,\pi_m}=0$ by causality: at the
latest time the noise is uncorrelated with the past. The change of
variables~\eqref{eq:TR} is needed when $O$ contains response operators, which
are not mapped onto themselves by time reversal.

{\it (iv) Intermediate times.}
If $\tau_m$ is not the earliest time, $\tau'_m$ is not the latest reversed
time, the correlation containing $\pi'_m$ does not vanish by causality, and no simple
relation follows.

\subsection{The two relations map onto each other}

Apply the dictionary~\eqref{eq:dictcorr} to the classical limit~\eqref{eq:cfdt}
of the quantum FDT. Let $O$ contain $m$ quantum legs, and let $O'$ be its
image, with $n_j$ on classical legs and $\pi_j$ on quantum legs. Multiplying
Eq.~\eqref{eq:cfdt} by $(i/\hbar)^m$ and using
$\partial_{t_\ell}=L^{-2}\partial_{\tau_\ell}$,
\begin{equation}
\Big(\frac{1}{2L^2}\Big)^{m+1}\avg{O'\,\pi_\ell}
=\frac{\beta}{L^2}\,\partial_{\tau_\ell}\,
\Big(\frac{1}{2L^2}\Big)^{m}\avg{O'\,n_\ell}
\quad\Longrightarrow\quad
\avg{O'\,\pi_\ell}=2\beta\,\partial_{\tau_\ell}\avg{O'\,n_\ell},
\end{equation}
which is Eq.~\eqref{eq:mftfdt}. The quantum relations at the earliest time
are mapped one to one onto the MFT relations, for any number of points and
any labels of the later legs. The MFT relations are exact in $\eps$, and the
quantum ones hold up to the relative corrections $(\ell_\beta/L)^4$ of
Section~\ref{sec:classlimit}. Conversely, requiring the two FDTs to match
fixes the prefactor $1/(2L^2)$ of the dictionary, which was obtained
independently from (a) and (b).

\section{Two- and three-point functions at leading order}
\label{sec:explicit}

We now evaluate the correlators entering the dictionary at leading order in
$\eps$, for arbitrary $D(n)$ and $\sigma(n)$. The method is the weak-noise
expansion of Appendix~\ref{app:weaknoise}: a cumulant of $\ell$ fields is
$O(\eps^{\ell-1})$, and its leading term is a sum of tree diagrams. In the following, we write the leading contribution (in $\eps$) to the correlation functions. We have to distinguish the correlation functions with insertion of the response field $p$ or the response operator $\pi$.

Write $n=n_0+\delta n$, and denote $D_0=D(n_0)$, $D_0'=D'(n_0)$,
$\sigma_0=\sigma(n_0)$, $\sigma_0'=\sigma'(n_0)$, $\kappa_0=\sigma_0/2D_0$, and $\kappa_0':=\kappa'(n_0)=\frac{\sigma_0'}{2D_0}-\frac{\kappa_0D_0'}{D_0}$.
In terms of $k_BT\,p$, the action~\eqref{eq:action} depends explicitly on $\eps$
and $T$ only through the product $\eps k_BT$. Hence a cumulant with $\ell$ legs, $m$ of
which are response fields or response operators, is of order
$\eps^{\ell-1}(k_BT)^{\ell-1-m}$: each correlation line carries $\eps k_BT$, each
response line $\eps$, the drift vertex $\eps^{-1}$ and the noise vertex $k_BT/\eps$.

\paragraph{Propagators and vertices.}
The quadratic part of the action \eqref{eq:action} is
\begin{equation}
S_2=\frac1\eps\int\!\dd\tau\!\int\!\dd z
\Big[p\,\partial_\tau \delta n-p\,D_0\partial^2_z \delta n
-\tfrac{k_BT}{2}\,\sigma_0(\partial_z p)^2\Big].
\label{eq:s2}
\end{equation}
With the heat kernel $\K(z,\tau)=(4\pi D_0\tau)^{-1/2}e^{-z^2/4D_0\tau}$, with
$z_{ij}=z_i-z_j$ and $\tau_{ij}=\tau_i-\tau_j$, the quadratic action~\eqref{eq:s2} gives the propagators
\begin{equation}
\avg{\delta n_1\,\delta n_2}=\eps\,k_BT\,\kappa_0\,\K(z_{12},|\tau_{12}|),\qquad
\avg{\delta n_1\,p_2}=\eps\,\theta(\tau_{12})\,\K(z_{12},\tau_{12}),\qquad
\avg{p_1\,p_2}=0 ,
\label{eq:prop}
\end{equation}
with $\theta$ the Heaviside function.
The first is the equilibrium equal-time variance $\eps k_BT\kappa_0\,\delta(z_{12})$, from
$\beta\F\simeq\beta\int\delta n^2/2\kappa_0$, transported by diffusion; the second is the
linear response to a force added to the right-hand side of Eq.~\eqref{eq:fh}.

Expanding $\partial_z(D(n)\partial_zn)$ and $\sigma(n)$ around $n_0$ in \eqref{eq:action}, the cubic part of the action reads
\begin{equation}
S_3=-\frac1\eps\int\!\dd\tau\,\dd z\,
\Big[\tfrac12\,D_0'\,(\partial_z^2p)\,\delta n^2
+\tfrac{k_BT}{2}\,\sigma_0'\,\delta n\,(\partial_zp)^2\Big] .
\label{eq:S3}
\end{equation}
The first vertex comes from the drift, the second from the noise.

\paragraph{Two-point cumulants.}
At this order $\pi\to-\sigma_0\partial_z^2p$, and for $\tau_1>\tau_2$, to leading order in $\eps$,
\begin{equation}
\cum{n_1n_2}=\eps\,k_BT\,\kappa_0\,\K(z_{12},\tau_{12}),\qquad
\avg{n_1\pi_2}=-\eps\,\sigma_0\,\partial_z^2\K(z_{12},\tau_{12})
=2\beta\,\partial_{\tau_2}\cum{n_1n_2},
\label{eq:twopt}
\end{equation}
where the last equality follows from the heat equation and
$\sigma_0=2D_0\kappa_0$: it is the FDT~\eqref{eq:mftfdt} for two-point correlators.

\paragraph{Three-point functions with response-field insertions.}
Each tree contains one vertex of Eq.~\eqref{eq:S3}, at a point $(y,s)$ that is
integrated over. An external density $n_j$ is attached to the vertex either by
a correlation line, $C_j\equiv\kappa_0\K(z_j-y,|\tau_j-s|)$, or, when it is
paired with the $p$ of the vertex, by a response line
$R_j\equiv\theta(\tau_j-s)\K(z_j-y,\tau_j-s)$. An external response field
$p_j$ is attached by $\bar R_j\equiv\theta(s-\tau_j)\K(z_j-y,s-\tau_j)$. With
$\partial\equiv\partial_y$ and $\int\equiv\int\dd s\,\dd y$, Wick's theorem
gives
\begin{align}
\cum{n_1n_2n_3}&=\eps^2(k_BT)^2\!\int\Big\{
D_0'\big[(\partial^2R_1)\,C_2C_3+(\partial^2R_2)\,C_3C_1+(\partial^2R_3)\,C_1C_2\big]
\nonumber\\
&\hspace{4.6em}
+\sigma_0'\big[(\partial R_1)(\partial R_2)\,C_3+(\partial R_2)(\partial R_3)\,C_1
+(\partial R_3)(\partial R_1)\,C_2\big]\Big\},
\label{eq:nnn}\\
\cum{n_1n_2p_3}&=\eps^2k_BT\!\int\Big\{
D_0'\big[(\partial^2R_1)\,C_2+(\partial^2R_2)\,C_1\big]
+\sigma_0'\,(\partial R_1)(\partial R_2)\Big\}\,\bar R_3,
\label{eq:nnp}\\
\cum{n_1p_2p_3}&=\eps^2D_0'\!\int(\partial^2R_1)\,\bar R_2\,\bar R_3,
\label{eq:npp}
\end{align}
and $\avg{p_1p_2p_3}=0$. See Eqs.~(\ref{eq:xxx},\ref{eq:xxp},\ref{eq:xpp}) in Appendix~\ref{app:weaknoise}.  The times are not ordered; the ordering enters
through the step functions. Replacing $n_j$ by $p_j$ amounts to
$k_BT\,C_j\to\bar R_j$, the terms containing $R_j$ being dropped. Causality is
manifest: $\bar R_3$ requires $s>\tau_3$, while $R_1$ and $R_2$ require
$s<\tau_1$ and $s<\tau_2$.

\paragraph{The three-point density cumulant.}
Let $\tau_3$ be the earliest time. In the part $s<\tau_3$ of
Eq.~\eqref{eq:nnn} all lines leave the vertex forward in time; by the
Einstein relation it integrates to the equilibrium cumulant
$\eps^2(k_BT)^2\kappa_0\kappa_0'\,\delta(z_{13})\delta(z_{23})$ (note
$\kappa_0\kappa_0'=-\kappa_0^3\fe'''(n_0)$), transported to $\tau_1$ and $\tau_2$ by
diffusion (Appendix~\ref{app:weaknoise}). For $\tau_1>\tau_2>\tau_3$, with
$\K_j\equiv\K(z_j-y,|\tau_j-s|)$,
\begin{multline}
\cum{n_1n_2n_3}=\eps^2(k_BT)^2\kappa_0\Big\{\kappa_0'\,\K(z_{13},\tau_{13})\,\K(z_{23},\tau_{23})
+\kappa_0D_0'\!\int_{\tau_3}^{\tau_1}\!\!\dd s\!\int\!\dd y\,(\partial^2\K_1)\,\K_2\,\K_3\\
+ \int_{\tau_3}^{\tau_2}\!\!\dd s\!\int\!\dd y\,
\big[\kappa_0D_0'\,\K_1\,\partial^2\K_2+\sigma_0'\,\partial\K_1\,\partial\K_2\big]\K_3\Big\}.
\label{eq:nnnord}
\end{multline}
In the mixed representation $n(k,\tau)=\int\dd z\,e^{-ikz}n(z,\tau)$, with
$k_1+k_2+k_3=0$ and $\omega_j=D_0k_j^2$, the time integrals are elementary:
\begin{multline}
\cum{n_1n_2n_3}=2\pi\delta(k_1{+}k_2{+}k_3)\,\eps^2(k_BT)^2\kappa_0\Big[
\kappa_0'\,e^{-\omega_1\tau_{13}-\omega_2\tau_{23}}
-\kappa_0D_0'k_1^2J_1\\
-\big(\kappa_0D_0'(k_1^2{+}k_2^2)+\sigma_0'k_1k_2\big)J_2\Big],
\label{eq:nnnk}
\end{multline}
where $J_1$ and $J_2$ are the integrals of
$e^{-\omega_1(\tau_1-s)-\omega_2|\tau_2-s|-\omega_3(s-\tau_3)}$ over
$\tau_2<s<\tau_1$ and $\tau_3<s<\tau_2$,
\begin{equation}
J_1=e^{-\omega_3\tau_{23}}\,
\frac{e^{-(\omega_2+\omega_3)\tau_{12}}-e^{-\omega_1\tau_{12}}}{2D_0k_2k_3},
\qquad
J_2=e^{-\omega_1\tau_{12}}\,
\frac{e^{-(\omega_1+\omega_2)\tau_{23}}-e^{-\omega_3\tau_{23}}}{2D_0k_1k_2} .
\label{eq:J}
\end{equation}
At equal times only the first term survives. For constant $D$ the
three terms combine, using $\sigma_0'=2D_0\kappa_0'$, into
$\cum{n_1n_2n_3}=\eps^2(k_BT)^2\kappa_0\kappa_0'\,\K(z_{12},\tau_{12})\,\K(z_{23},\tau_{23})$.

\paragraph{Three-point functions with response operators.}
By the FDT~\eqref{eq:mftfdt}, the cumulants with $\pi$ at the earliest time
follow from those with $n$ there: for $\tau_3$ earliest,
\begin{equation}
\cum{n_1n_2\pi_3}=2\beta\,\partial_{\tau_3}\cum{n_1n_2n_3},\qquad
\cum{n_1\pi_2\pi_3}=2\beta\,\partial_{\tau_3}\cum{n_1\pi_2n_3}.
\label{eq:fdt3}
\end{equation}
We have checked the first relation on the explicit expressions, by inserting
Eqs.~\eqref{eq:prop} and~\eqref{eq:nnp} into Eq.~\eqref{eq:nnpi} and comparing
with Eq.~\eqref{eq:nnn}: it holds for
arbitrary $D(n)$ and $\sigma(n)$ and fails if the $\sigma_0'$ term of $\pi_3$ is
omitted (Appendix~\ref{app:weaknoise} shows the mechanism). The structure
that the FDT leaves free is the response at the intermediate time. Only the
drift vertex contributes to $\cum{n_1p_2n_3}$, and Eq.~\eqref{eq:npin} gives,
for $\tau_1>\tau_2>\tau_3$,
\begin{multline}
\cum{n_1\pi_2n_3}=-\eps^2 k_BT\,\kappa_0\Big\{\sigma_0D_0'\,\partial_{z_2}^2\!
\int_{\tau_2}^{\tau_1}\!\!\dd s\!\int\!\dd y\,
\big[\partial_y^2\K(z_1-y,\tau_1-s)\big]\\
\times\K(y-z_2,s-\tau_2)\,\K(y-z_3,s-\tau_3)
+\sigma_0'\,\partial_{z_2}\big[\K(z_{23},\tau_{23})\,\partial_{z_2}\K(z_{12},\tau_{12})\big]\Big\},
\label{eq:npinexpl}
\end{multline}
where the inner derivative acts on $\K(z_{12},\tau_{12})$ only, or, in the
mixed representation,
\begin{equation}
\cum{n_1\pi_2n_3}=-2\pi\delta(k_1{+}k_2{+}k_3)\,\eps^2 k_BT\,\kappa_0\Big[
\sigma_0'\,k_1k_2\,e^{-\omega_1\tau_{12}-\omega_3\tau_{23}}
+\sigma_0D_0'\,k_1^2k_2^2\,J_1\Big].
\label{eq:npink}
\end{equation}
The two terms have a transparent origin. The potential applied at $\tau_2$
drives the current $\frac12\sigma(n)\partial_zf$; its fluctuating part
$\frac12\sigma_0'\,\delta n_2\,\partial_zf$ is correlated with $n_3$ and
propagates to $n_1$ (term in $\sigma_0'$). The density perturbation that the
potential creates also meets, through the density dependence of $D$, the
fluctuation emitted at $\tau_3$ (term in $D_0'$). Both terms vanish for
linear fluctuating hydrodynamics, $D_0'=\sigma_0'=0$, in which all cumulants
beyond the second vanish.

\paragraph{Examples.}
For independent particles, $\fe=k_BT(n\ln n-n)$, $D=1$ and $\sigma=2n/k_BT$, so that $\kappa_0=n_0/k_BT$ and
$\kappa_0'=1/k_BT$:
$\cum{n_1n_2n_3}=\eps^2n_0\,\K(z_{12},\tau_{12})\K(z_{23},\tau_{23})$ and
$\cum{n_1\pi_2n_3}=-2\beta\eps^2n_0\,\partial_{z_2}[\K(z_{23},\tau_{23})\,
\partial_{z_2}\K(z_{12},\tau_{12})]$. In microscopic variables ($\eps=1$)
these coincide with the direct computation for independent random walkers, for
which a cumulant is $n_0$ times the joint probability density of one walker,
and a potential adds the drift $\beta\,\partial_xf$ to each walker. For the symmetric
exclusion process, $D=1$ and $\sigma=2n(1-n)/k_BT$, both expressions are multiplied
by $(1-n_0)(1-2n_0)$ and vanish at half filling.

\paragraph{Quantum three-point functions.}
By the dictionary~\eqref{eq:three} and Eq.~\eqref{eq:fdt3}, the four nested
structures at $t_1>t_2>t_3$ are given at hydrodynamic scales by two functions,
$C_{nnn}\equiv\cum{n_1n_2n_3}$ and
$R_{n\pi n}\equiv\frac{1}{2L^2}\cum{n_1\pi_2n_3}$:
\begin{equation}
\begin{aligned}
\tfrac14\cum{\{\{\rho_1,\rho_2\},\rho_3\}}&\simeq C_{nnn},
&\qquad
\tfrac{i}{2\hbar}\cum{[\{\rho_1,\rho_2\},\rho_3]}&\simeq\beta\,\partial_{t_3}C_{nnn},\\[2pt]
\tfrac{i}{2\hbar}\cum{\{[\rho_1,\rho_2],\rho_3\}}&\simeq R_{n\pi n},
&\qquad
\big(\tfrac i\hbar\big)^2\cum{[[\rho_1,\rho_2],\rho_3]}&\simeq\beta\,\partial_{t_3}R_{n\pi n},
\end{aligned}
\label{eq:quantum3}
\end{equation}
with $\partial_{t_3}=L^{-2}\partial_{\tau_3}$. The right column is the content
of the FDT. The function $R_{n\pi n}$, the response of the two-time correlation
$\avg{\rho_1\rho_3}$ to a potential applied at the intermediate time, is not
fixed by equilibrium identities on either side. More generally, at $\ell$
points the FDT pairs the $2^{\ell-1}$ nested structures according to the label
of the earliest leg and leaves $2^{\ell-2}$ independent ones: one, two and
four for $\ell=2,3,4$. From three points on, the correspondence therefore has
content beyond the FDT, and $R_{n\pi n}$, which is controlled by $D_0'$ and
$\sigma_0'$ through Eq.~\eqref{eq:npinexpl}, provides a direct test of it, in
the spirit of the lattice-gas test of the three-point density cumulant in
Ref.~\cite{DelacretazMishra2024}.

\section{Conclusions}

At hydrodynamic scales the Keldysh correlators of a conserved density in a
diffusive quantum system are MFT correlators, through the
replacement~\eqref{eq:dictionary}: anticommutators become densities and
commutators become the composite response operator
$\pi=-\partial_z(\sigma(n)\partial_z p)$. The equilibrium constraints on the two
sides, KMS and time reversal, map onto each other, with quantum corrections of
relative order $(\ell_\beta/L)^4$. At leading order in the noise the two- and
three-point functions follow from two cubic vertices, controlled by $D'(n_0)$
and $\sigma'(n_0)$. At three points the four nested structures reduce to the
density cumulant and to the response $R_{n\pi n}$ at the intermediate time, which
equilibrium does not constrain in such a simple form.

The derivation of the dictionary uses local, not global, equilibrium: the
potential enters through the local free energy. We therefore expect the correspondence \eqref{eq:dictionary} to
apply also when the temperature is uniform but the density is out of
equilibrium, as in boundary-driven steady states or in the relaxation of
inhomogeneous initial states, which are the natural domain of MFT. There the
FDT of Section~\ref{sec:fdt} no longer holds and all response correlators
carry independent information, so that the explicit expressions of Section~\ref{sec:explicit} have to be modified. When the temperature varies in space, energy is a second slow mode and a single-density description no longer applies.

\vspace{0.5cm}

{\it Acknowledgments.} We thank L. Delacr\'etaz and S. Hartnoll for useful comments. LF is partly supported by the CNRS and the French government through the France 2030 program (PhOM - Graduate School of Physics), under reference ANR-11-IDEX-0003 (Project Mascotte). DB is partly supported by the CNRS, the ENS and the Simons Foundation via the Simons Collaboration on Probabilistic
Paths to QFT.

{\it Generative AI statement.}
This manuscript emerged from notes produced by both authors independently of any AI use prior to 2026.
Large language models, primarily Anthropic’s Claude Opus 5.5, were used to synthesize those notes, to simplify some of the proofs or statements and to help write the manuscript. All results were checked
by the authors, who take full responsibility for the content.

\appendix
\section{Weak-noise expansion for a finite number of variables}
\label{app:weaknoise}

MFT is the field-theoretic version of a weak-noise stochastic differential
equation. We collect here the basic formulas in the finite-dimensional case,
\begin{equation}
\dd X^i=u^i(X)\,\dd t+\sqrt\eps\,\dd\xi^i,\qquad
\dd\xi^i\,\dd\xi^j=g^{ij}(X)\,\dd t,\qquad i=1,\dots,N,
\label{eq:sde}
\end{equation}
with $g$ positive definite and summation over repeated indices. The MSR weight
is $e^{-S}$ with
\begin{equation}
S[x,p]=\frac1\eps\int\!\dd s\,\Big[p_i\big(\dot x^i-u^i(x)\big)
-\tfrac12\,p_i\,g^{ij}(x)\,p_j\Big]+\frac1\eps\,S_0\big(x(s_i)\big),
\label{eq:Ssde}
\end{equation}
where the initial condition at time $s_i$ is drawn from $e^{-S_0/\eps}$. A force added to
the drift, $u\to u+h$, changes $S$ by $-\frac1\eps\int p_ih^i$, so that
$\delta\avg{Y}/\delta h^i(s)=\eps^{-1}\avg{Y\,p_i(s)}$ for any observable $Y$. Correlations of $p$
alone vanish, and so does any correlation whose latest time carries a $p$.
Since $S$ is quadratic in $p$, inside correlation functions
$\dot x^i=u^i(x)+g^{ij}(x)p_j$: the variable $q^i\equiv g^{ij}(x)p_j$ plays the
role of the noise $\sqrt\eps\,\dot\xi^i$.

\paragraph{Detailed balance and potentials.}
Detailed balance holds, at leading order in $\eps$, if there exists a function $S_0(x)$ such that,
\begin{equation}
2u^i(x)=-g^{ij}(x)\,\partial_jS_0(x),
\label{eq:dbsde}
\end{equation}
in which case $e^{-S_0/\eps}$ is stationary (up to $O(\eps)$ corrections that
do not affect the leading order). The integrability condition for \eqref{eq:dbsde} reads $\partial_j (g_{ik}u^k)=\partial_i (g_{jk}u^k)$, with $g_{ij}$ the inverse of $g^{ij}$.
A potential, $S_0\to S_0-f_ix^i$, then adds $\frac12g^{ij}f_j$ to the drift, and
$\delta\avg{Y}/\delta f_i(s)=\frac1{2\eps}\avg{Y\,q^i(s)}$. We assume detailed balance in the following.

MFT corresponds to mapping
$\eps\leadsto\eps k_BT$, $x^i\leadsto\delta n(z)$, $p_i\leadsto k_BT\,p(z)$, $u\leadsto\partial_z(D(n)\partial_zn)$,
$g\leadsto-\Delta_\sigma$, $S_0\leadsto\F$, and $q\leadsto k_BT\,\pi$. Under this map
the action~\eqref{eq:Ssde} becomes the MFT action~\eqref{eq:action}, and
$\frac{1}{2\eps}\avg{Y\,q}$ becomes $\frac{1}{2\eps}\avg{Y\,\pi}$.

\paragraph{Tree expansion.}
All terms of $S$, and the sources $\frac1\eps\int(\lambda_ix^i+\dots)$, carry
the prefactor $1/\eps$. Hence $\ln Z=\eps^{-1}W+O(\eps^0)$, where $W$ is the
saddle-point value, i.e.\ the Legendre transform of the action. Its Taylor
coefficients are tree diagrams, with the inverse of the quadratic part of $S$
as propagator and minus the higher derivatives of $S$ as
vertices~\cite{ZinnJustin2002}. Each line carries a factor $\eps$ and each
vertex a factor $\eps^{-1}$. A connected tree with $\ell$ external legs and
$v$ vertices has $\ell+v-1$ lines, so that a cumulant of $\ell$ variables is
$O(\eps^{\ell-1})$. Loops are smaller by powers of $\eps$ and hence sub-leading. For $\ell=2$ there
is one line, $O(\eps)$; for $\ell=3$, three lines and one cubic vertex,
$O(\eps^2)$; for $\ell=4$, five lines and two cubic vertices, or four lines and
one quartic vertex, $O(\eps^3)$.

Let $x=0$ be a stable fixed point of the drift, and expand
\begin{equation}
u^i(x)=-A^i_{\ j}x^j+\tfrac12B^i_{\ jk}x^jx^k+\dots,\qquad
g^{ij}(x)=\sigma^{ij}+\alpha^{ij}_{\ \ k}x^k+\dots
\label{eq:expand}
\end{equation}
The quadratic part of the action is
\begin{equation}
S_2=\frac1\eps\int\!\dd s\,\Big[p_i\big(\dot x^i+A^i_{\ j}x^j\big)
-\tfrac12\,p_i\,\sigma^{ij}\,p_j\Big].
\label{eq:S2sde}
\end{equation}
The propagators are
\begin{equation}
\begin{aligned}
\avg{x^i(t)\,p_j(s)}&=\eps\,R(t-s)^i_{\ j},&\qquad R(t)&=\theta(t)\,e^{-tA},\\
\avg{x^i(t)\,x^j(s)}&=\eps\,C(t-s)^{ij},&\qquad C(t)&=e^{-tA}C_0\quad(t\ge0),
\end{aligned}
\label{eq:propsde}
\end{equation}
with $C(-t)=C(t)^{\mathsf T}$, $\avg{p_ip_j}=0$, and $C_0$ the stationary
covariance, $AC_0+C_0A^{\mathsf T}=\sigma$. The cubic part of the action is
\begin{equation}
S_3=-\frac1\eps\int\!\dd s\,\Big[\tfrac12B^i_{\ jk}\,p_i\,x^jx^k
+\tfrac12\,\alpha^{ij}_{\ \ k}\,p_ip_j\,x^k\Big].
\label{eq:S3sde}
\end{equation}

For three points at times $t_1,t_2,t_3$, write $R_a\equiv R(t_a-s)$,
$C_a\equiv C(t_a-s)$ and $\bar R_a\equiv R(s-t_a)$, with $s$ the time of the
vertex. Wick's theorem gives
\begin{multline}
\cum{x_1^ax_2^bx_3^c}=\eps^2\!\int\!\dd s\,\Big\{B^i_{\ jk}\big[
(R_1)^a_{\ i}(C_2)^{bj}(C_3)^{ck}+(R_2)^b_{\ i}(C_1)^{aj}(C_3)^{ck}
+(R_3)^c_{\ i}(C_1)^{aj}(C_2)^{bk}\big]\\
+\alpha^{ij}_{\ \ k}\big[(R_1)^a_{\ i}(R_2)^b_{\ j}(C_3)^{ck}
+(R_1)^a_{\ i}(R_3)^c_{\ j}(C_2)^{bk}+(R_2)^b_{\ i}(R_3)^c_{\ j}(C_1)^{ak}\big]\Big\}.
\label{eq:xxx}
\end{multline}
The cumulants with response fields follow by the replacement $C_m\to\bar R_m$
for each $p_m$, dropping the terms that contain $R_m$, which gives:
\begin{align}
\cum{x_1^ax_2^b\,p_{3c}}&=\eps^2\!\int\!\dd s\,\Big\{B^i_{\ jk}\big[
(R_1)^a_{\ i}(C_2)^{bj}+(R_2)^b_{\ i}(C_1)^{aj}\big]
+\alpha^{ij}_{\ \ k}(R_1)^a_{\ i}(R_2)^b_{\ j}\Big\}(\bar R_3)^k_{\ c},
\label{eq:xxp}\\
\cum{x_1^a\,p_{2b}\,p_{3c}}&=\eps^2\!\int\!\dd s\;B^i_{\ jk}\,
(R_1)^a_{\ i}(\bar R_2)^j_{\ b}(\bar R_3)^k_{\ c},
\label{eq:xpp}
\end{align}
and $\avg{p_1p_2p_3}=0$. The times are not ordered; the ordering enters
through the step functions, but one may choose $t_1>t_2>t_3$ for simplicity.

Under the MFT correspondence above, with
$A\leadsto-D_0\partial_z^2$, $\sigma\leadsto-\sigma_0\partial_z^2$, and $B$, $\alpha$
read off from Eq.~\eqref{eq:S3}, these are Eqs.~\eqref{eq:nnn}--\eqref{eq:npp}.

\paragraph{Detailed balance at cubic order.}
Write $S_0=\frac12H_{ij}x^ix^j+\frac16\Lambda_{ijk}x^ix^jx^k+\dots$
with $H_{ij}$ and $\Lambda_{ijk}$ totally symmetric.
Equation~\eqref{eq:dbsde} at first and second order in $x$ gives
\begin{equation}
A=\tfrac12\,\sigma H,\qquad
B^i_{\ jk}=-\tfrac12\,\sigma^{il}\Lambda_{ljk}
-\tfrac12\big(\alpha^{il}_{\ \ j}H_{lk}+\alpha^{il}_{\ \ k}H_{lj}\big).
\label{eq:dbcubic}
\end{equation}
The first relation gives $C_0=H^{-1}$ and $AC_0=\frac12\sigma$. The second fixes
the drift nonlinearity $B$ in terms of $g$ and $S_0$; equivalently, the
combination of $B$ and $\alpha$ on its right-hand side, with the index $i$
lowered by $\sigma^{-1}$, must be totally symmetric, which is the integrability
condition of Eq.~\eqref{eq:dbsde} at this order. The equal-time third cumulant
is $-\eps^2C_0^{ai}C_0^{bj}C_0^{ck}\Lambda_{ijk}$.

In MFT, $H\leadsto 1/\kappa_0$ and
$\Lambda\leadsto\fe'''(n_0)=-\kappa_0'/\kappa_0^2$, which, with
$\eps\leadsto\eps k_BT$, gives $\eps^2(k_BT)^2\kappa_0\kappa_0'$.

\paragraph{FDT at leading order in $\eps$.}
Under Eq.~\eqref{eq:dbsde}, the change of variables
$x'(s')=x(s)$, $p'(s')=p(s)-2g^{-1}(x(s))\,\dot x(s)$, $s'=s_i+s_f-s$, leaves
$S$ invariant, by the computation of Section~\ref{sec:mftfdt} with
$-\Delta_\sigma\leadsto g$. For $t_m$ earlier than all times in $O$, a product of
$x$'s and $q$'s, the argument of Appendix~\ref{app:fdtproof} then gives
\begin{equation}
\avg{O\,q^i_m}=2\,\partial_{t_m}\avg{O\,x^i_m},
\label{eq:fdtsde}
\end{equation}
which is Eq.~\eqref{eq:mftfdt} under $q\leadsto k_BT\,\pi$. At two points and leading order,
$\avg{x_1q_2}=\eps\,R(t_{12})\sigma=2\eps\,e^{-t_{12}A}AC_0
=2\,\partial_{t_2}\avg{x_1x_2}$.

At three points, with $t_1,t_2>t_3$, the check on the explicit
expressions shows how the ingredients combine. Split the integral in
Eq.~\eqref{eq:xxx} at $s=t_3$. For $s<t_3$ all lines leave the vertex forward
in time, and the integral builds the equal-time cumulant at $t_3$, transported
by the linear dynamics:
\begin{equation}
\cum{x_1^ax_2^bx_3^c}\big|_{s<t_3}
=-\eps^2\big(e^{-t_{13}A}C_0\big)^{ai}\big(e^{-t_{23}A}C_0\big)^{bj}C_0^{ck}\,
\Lambda_{ijk} .
\label{eq:static}
\end{equation}
For $s>t_3$ the point 3 is attached by $C(t_3-s)^{ck}=(\bar R_3C_0)^{kc}$, so
this part equals $\cum{x_1x_2p_3}$ with $\bar R_3\to\bar R_3C_0$. Since
$2\partial_{t_3}(\bar R_3C_0)=2\bar R_3AC_0=\bar R_3\sigma$, its
$2\partial_{t_3}$ derivative is $\cum{x_1^ax_2^b\,p_{3k}}\sigma^{kc}$, plus a
boundary term from $s=t_3$. With Eq.~\eqref{eq:dbcubic}, the terms in
$\Lambda$ of this boundary term cancel those of $2\partial_{t_3}$ applied to
Eq.~\eqref{eq:static}, and the remainder is
$\eps^2\alpha^{cl}_{\ \ m}\big[C(t_{13})^{am}R(t_{23})^b_{\ l}
+C(t_{23})^{bm}R(t_{13})^a_{\ l}\big]$. This is the contribution of the
$x$-dependence of $g$ in $q_3=\sigma p_3+\alpha\,x_3p_3+\dots$, evaluated
with two-point functions. Hence
\begin{equation}
\cum{x_1x_2q_3}=2\,\partial_{t_3}\cum{x_1x_2x_3}+O(\eps^3),
\end{equation}
which in MFT is the first relation of Eq.~\eqref{eq:fdt3}. With $q_3$ replaced
by $\sigma p_3$, the relation fails as soon as $\alpha\neq0$: the composite
nature of the response operator is required by detailed balance, as mentioned in the main text.

\section{Proof of the fluctuation--dissipation relations in MFT}
\label{app:fdtproof}

We prove Eq.~\eqref{eq:mftfdt} from the invariance~\eqref{eq:inv} of the
action under the change of variables~\eqref{eq:TR}, and from causality.
Let $O$ be a product of densities and operators $\pi_j$ at times later than
$\tau_m$; for definiteness $O=N\,\pi_j$, with $N$ a product of densities. The
proof has three steps.

\smallskip\noindent
\emph{1. Change of variables.} We perform the change of
variables~\eqref{eq:TR} in $\avg{N\,\pi_j\,\pi_m}$. The weight is invariant by
Eq.~\eqref{eq:inv}. Since $\pi=-\Delta_\sigma\,p$, $p=p'+2\beta\psi$ and
$\Delta_\sigma\psi=-\partial_\tau n=\partial_{\tau'}n'$, each response operator becomes
\begin{equation}
\pi=\pi'-2\beta\,\partial_{\tau'}n' ,
\label{eq:pishift}
\end{equation}
with $\pi'\equiv-\partial_z(\sigma(n')\partial_zp')$ at the reversed time. The
operator $\Delta_\sigma$ in $\pi$ cancels the nonlocal $\Delta_\sigma^{-1}$ of $\psi$, so that the
shift is the time derivative of a local density. Denoting by $N^R$ the product
of the reversed densities,
\begin{equation}
\avg{N\,\pi_j\,\pi_m}
=\avg{N^R\,\big(\pi'_j-2\beta\,\partial_{\tau'}n'_j\big)
\big(\pi'_m-2\beta\,\partial_{\tau'}n'_m\big)} .
\label{eq:step1}
\end{equation}

\smallskip\noindent
\emph{2. Causality.} Since $\tau_m$ is the earliest time, $\tau'_m$ is the
latest reversed time. The term containing $\pi'_m$ vanishes: a correlation whose
latest time carries a response operator is zero, whatever the operators at
earlier times, including other response operators. Only the term with
$-2 \beta\,\partial_{\tau'}n'_m$ remains.

\smallskip\noindent
\emph{3. Back to the original variables.} We undo the change of variables. The
transformation is an involution, so the combination
$\pi'_j-2\beta\,\partial_{\tau'}n'_j$ is again $\pi_j$, by Eq.~\eqref{eq:pishift}, and
$\partial_{\tau'}n'_m=-\partial_\tau n_m$. Therefore
\begin{equation}
\avg{N\,\pi_j\,\pi_m}=2\beta\,\partial_{\tau_m}\avg{N\,\pi_j\,n_m} .
\end{equation}
The same steps apply with any number of operators $\pi_j$ and local functions of
the density in $O$, which gives Eq.~\eqref{eq:mftfdt}. The later operators
$\pi_j$ play no role: they are transformed in step~1 and restored in step~3, and
are never expanded.

\bibliographystyle{unsrt}
\bibliography{biblio}

\end{document}